\documentclass[aps,prd,twocolumn,superscriptaddress,showpacs,showkeys,
nofootinbib]{revtex4-1}

\usepackage{latexsym}
\usepackage{amsmath}
\usepackage{amssymb}
\usepackage{amsfonts}
\usepackage{multirow}
\usepackage{color}

\usepackage{supertabular}
\usepackage{placeins}
\usepackage{epsfig}
\usepackage{graphicx}
\usepackage{hyperref}
\hypersetup{colorlinks=true,linkcolor=blue,urlcolor=blue,citecolor=green}

\newcommand{\ket}[1]{|#1\rangle}

\newlength{\figph}
\newcommand{\figfile}[2]{%
  \IfFileExists{#2.pdf}{\includegraphics[width=#1]{#2.pdf}}{%
  \IfFileExists{#2.png}{\includegraphics[width=#1]{#2.png}}{%
  \IfFileExists{figuras/#2.pdf}{\includegraphics[width=#1]{figuras/#2.pdf}}{%
  \IfFileExists{figuras/#2.png}{\includegraphics[width=#1]{figuras/#2.png}}{%
  \setlength{\figph}{#1}\setlength{\figph}{0.55\figph}%
  \fbox{\parbox[c][\figph][c]{#1}{\centering
    {\color{red}\bf Figure pending}\\[2pt]\texttt{\detokenize{#2}}}}}}}}}

\begin{document}

\title{Coupled-channel $\bar KN$ interaction in a constituent quark model}

\author{M.~Conde-Correa}
\email[]{mconde@estud.usfq.edu.ec}
\affiliation{Departamento de Física, Colegio de Ciencias e Ingeniería,
Universidad San Francisco de Quito, Quito 17901, Ecuador.}

\author{T.~Aguilar}
\affiliation{Departamento de Física, Colegio de Ciencias e Ingeniería,
Universidad San Francisco de Quito, Quito 17901, Ecuador.}

\author{A. Capelo-Astudillo}
\affiliation{Escuela Superior Politécnica del Litoral, Facultad de Ciencias Naturales y Matemáticas, Guayaquil, Ecuador.}

\author{A.~Duenas-Vidal}
\email[]{alvaro.duenas@epn.edu.ec}
\affiliation{Departamento de F\'isica, Escuela Polit\'ecnica Nacional, Quito 170143, Ecuador.}

\author{J.~Segovia}
\email[]{jsegovia@upo.es}
\affiliation{Departamento de Sistemas F\'\i sicos, Qu\'\i micos y Naturales, Universidad Pablo de Olavide, Avenida Rectora Rosario Valpuesta 1, 41089, Dos Hermanas, Sevilla, Spain.}

\author{P.~G.~Ortega}
\email[]{pgortega@usal.es}
\affiliation{Departamento de F\'isica Fundamental and Instituto Universitario de F\'isica
Fundamental y Matem\'aticas (IUFFyM), Universidad de Salamanca, E-37008 Salamanca, Spain}

\date{\today}
\begin{abstract}
We extend our previous constituent quark model analysis of the $\bar KN$
interaction, in which the coupling to the inelastic channels was described
by an optical potential, to an explicit coupled-channel calculation including
the open $\pi\Lambda$ and $\pi\Sigma$ channels, together with $\bar KN$,
$\eta\Lambda$ and $\eta\Sigma$, in the particle basis. The meson-baryon
interaction obtained with the resonating group method is supplemented by the
coupling to bare three-quark $J^P=\frac{1}{2}^-$ states, whose flavour
structure is fixed by $SU(3)$ symmetry and whose masses are left free. The model
is fitted simultaneously to the low-energy $K^-p$ cross sections into all
open channels, the threshold branching
ratios, the kaonic hydrogen shift and width measured by SIDDHARTA-2, the
$\pi\Sigma$ line shapes in $\gamma p\to K^+\pi\Sigma$ measured by CLAS, and
the $K^-p$ femtoscopic correlation function measured by ALICE. The bare
masses preferred by the data are compatible with quark-model predictions of
the baryon spectrum for the lowest $\Lambda^*$ and the $\Sigma^*$, while the second $\Lambda^*$ lies somewhat above them. The $\Lambda(1405)$ appears as a single pole at
$(1431.1\pm2.6)-i\,(35.3\pm4.1)$ MeV, which emerges from the $\bar KN$
threshold as a quasi-bound state generated by the coupling to the lowest bare
$\Lambda^*$ state, while the bare state itself becomes a $\Lambda(1670)$ candidate with a
dominant $\eta\Lambda$ coupling.
\end{abstract}

\maketitle

\section{Introduction}

The $\bar KN$ interaction near threshold is one of the cornerstones of
strangeness nuclear physics. Its strongly attractive isoscalar component is
responsible for the $\Lambda(1405)$~\cite{Dalitz:1959dn,Dalitz:1960du,PhysRevLett.6.698},
a $J^P=\frac{1}{2}^-$ state~\cite{CLAS:2014tbc} located $27$ MeV below the
$K^-p$ threshold, and it determines the properties of kaonic atoms and the
possible existence of kaonic nuclei (see
Refs.~\cite{Iwasaki:2022gwz,Hyodo:2022xhp} for a review). The nature of the
$\Lambda(1405)$, with a two-pole structure emerging from the
$\pi\Sigma$--$\bar KN$ coupled-channel dynamics, has been extensively
discussed (see, e.g.,
Refs.~\cite{Hyodo:2011ur,Mai:2020ltx,Meissner:2020khl,Jido:2003cb,Oller:2000fj,Ikeda:2011pi,Ikeda:2012au,Guo:2012vv,Mai:2014xna,Nieves:2024dcz,Lu:2022hwm}).
Most of these analyses solve the coupled-channel equations in the
on-shell approximation. A fully off-shell treatment, in momentum space and
with a finite cutoff regulator as in the present work, has recently been
carried out up to next-to-leading order in unitarized chiral perturbation
theory~\cite{Xie:2026hpp}, with pole positions and femtoscopic correlation
functions consistent with those of the on-shell approach.

In a previous work~\cite{Conde-Correa:2024qzh} we analyzed the $\bar KN$
interaction in the framework of a constituent quark model
(CQM)~\cite{Vijande:2004he,Segovia:2008zz,Fernandez:2019ses}, whose
parameters are constrained from previous studies of the hadron
phenomenology. The $\bar KN$ interaction was derived with the resonating
group method (RGM)~\cite{Wheeler:1937zza,Tang:1978zz}, and the coupling to
the lower meson-baryon channels and to the baryon spectrum was modeled by
means of an optical potential fitted to the elastic and charge-exchange
cross sections. Within this simple framework, two poles were found in the
isoscalar sector, in agreement with the two-pole picture of the
$\Lambda(1405)$.

An optical potential, however, only accounts for the loss of $\bar KN$ flux:
the $\pi\Lambda$ and $\pi\Sigma$ channels, which are open at the $\bar KN$
threshold and into which the $\Lambda(1405)$ decays, are not described
explicitly, and neither are the observables related to them. In this work we
remove this limitation. The quark-model interaction is now computed in the
eight $S=-1$ meson-baryon channels in the particle basis, which
include the open $\pi\Lambda$ and $\pi\Sigma$ channels and treat exactly the
isospin breaking due to the different thresholds within the isospin
multiplets. The effect of the baryon spectrum, which the optical potential
also absorbed, is included explicitly through the coupling to low-lying bare
three-quark $J^P=\frac{1}{2}^-$ states, acting in the $s$-channel, with a
flavour structure fixed by $SU(3)$ symmetry. Their masses are left free and
determined by the data, so that they can be compared with the predictions of
quark models of the baryon
spectrum~\cite{Isgur:1978xj,Capstick:1986ter,Santopinto:2014opa}.

The explicit treatment of the inelastic channels allows us to confront the
model with a wide set of observables: the low-energy $K^-p$ cross sections
into all open channels, including $K^-p\to\eta\Lambda$ near its threshold,
which is dominated by the $\Lambda(1670)$~\cite{CrystalBall:2001uhc}; the threshold
branching ratios~\cite{Tovee:1971ga,Nowak:1978au}; the shift and width of the $1s$
level of kaonic hydrogen, recently measured with improved precision by
SIDDHARTA-2~\cite{Bazzi:2026zmc}; the $\pi\Sigma$ line shapes of the
$\Lambda(1405)$ in photoproduction measured by CLAS~\cite{CLAS:2013rjt}; and the
$K^-p$ femtoscopic correlation function measured by ALICE in pp
collisions~\cite{ALICE:2019gcn,ALICE:2022yyh}, which is sensitive to the
short-distance part of the interaction and to the conversion between $K^-p$
and the inelastic channels.

The paper is organized as follows: After this introduction,
Sec.~\ref{sec:model} presents the theoretical framework and the
observables. The fitting procedure is described in Sec.~\ref{sec:fit}. In
Sec.~\ref{sec:results} the results are analyzed and discussed. Finally, we
summarize and draw some conclusions in Sec.~\ref{sec:summary}.

\section{Theoretical Framework}\label{sec:model}

\subsection{Quark-model interaction}

In this calculation we will explore the $J^P=\frac{1}{2}^-$ sector with $S=-1$ strangeness.
We include the following eight meson-baryon channels (thresholds in MeV in parentheses) in relative $S$-wave:
$\pi^0\Lambda$  (1250.66), $\pi^0\Sigma^0$ (1327.62), $\pi^-\Sigma^+$ (1328.94),
$\pi^+\Sigma^-$ (1337.02), $K^-p$ (1431.95), $\bar K^0n$ (1437.18), $\eta\Lambda$ (1663.55), $\eta\Sigma^0$ (1740.50).

The meson-baryon interaction is derived from the same CQM used in
Refs.~\cite{Conde-Correa:2024qzh,Ortega:2012cx}, with all the parameters fixed from previous
studies of the hadron
phenomenology~\cite{Vijande:2004he,Segovia:2008zz,Fernandez:2019ses,Ortega:2022tbl}.
The interaction between hadrons is obtained with the RGM, using hadron wave
functions computed with the same model, as described in detail in
Ref.~\cite{Conde-Correa:2024qzh}. With respect to that work, besides the direct Goldstone-boson
exchanges and the annihilation diagrams, the interaction
now includes the quark-exchange diagrams that connect the
different meson-baryon channels, and it is computed for the full set of
channels.
For the sake of clarity, we will briefly describe the meson-baryon interaction used in this work.

The interaction can be split into a direct kernel, with no quark exchange between clusters, and an exchange kernel. The direct potential is
\begin{align}
&
V_{D}(\vec{P}',\vec{P}) = \sum_{i\in A, j\in B} \int d\vec{p}_{A'} d\vec{p}_{B'} d\vec{p}_{A} d\vec{p}_{B} \times \nonumber \\
&
\times \phi_{A'}^{\ast}(\vec{p}_{A'}) \phi_{B'}^{\ast}(\vec{p}_{B'})
V_{ij}(\vec{P}',\vec{P}) \phi_{A}(\vec{p}_{A}) \phi_{B}(\vec{p}_{B}) \,,
\end{align}
where $V_{ij}$ is the CQM potential between quark $i$ of meson $A$ and quark $j$ of baryon $B$, and $\phi_{A(B)}$ are the wave functions of the meson~(baryon). As the color-dependent OGE and confinement terms vanish between two color singlets, only annihilation diagrams and Goldstone-boson exchanges between light quarks can contribute to the direct potential.

The exchange kernel describes the quark rearrangement between the clusters,
\begin{align}
K_E(\vec P',\vec P_i) &= H_E(\vec P',\vec P_i) - E_T\, N_E(\vec P',\vec P_i) \,,
\end{align}
which is non-local and energy dependent. Here $E_T$ is the total energy of the system and $\vec P_i$ a continuous parameter. The exchange Hamiltonian and normalization kernels are
\begin{subequations}
\begin{align}
&
H_{E}(\vec{P}',\vec{P}_{i}) = \int d\vec{p}_{A'}
d\vec{p}_{B'} d\vec{p}_{A} d\vec{p}_{B} d\vec{P} \phi_{A'}^{\ast}(\vec{p}_{A'}) \times \nonumber \\
&
\times  \phi_{B'}^{\ast}(\vec{p}_{B'})
{\cal H}(\vec{P}',\vec{P}) {\cal P} \left[\phi_A(\vec{p}_{A}) \phi_B(\vec{p}_{B}) \delta^{(3)}(\vec{P}-\vec{P}_{i}) \right] \,,\\
&
N_{E}(\vec{P}',\vec{P}_{i}) = \int d\vec{p}_{A'}
d\vec{p}_{B'} d\vec{p}_{A} d\vec{p}_{B} d\vec{P} \phi_{A'}^{\ast}(\vec{p}_{A'}) \times \nonumber \\
&
\times  \phi_{B'}^{\ast}(\vec{p}_{B'})
{\cal P} \left[\phi_A(\vec{p}_{A}) \phi_B(\vec{p}_{B}) \delta^{(3)}(\vec{P}-\vec{P}_{i}) \right] \,,
\end{align}
\end{subequations}
where ${\cal H}$ is the quark-level Hamiltonian and ${\cal P}$ is the quark-exchange operator between clusters.

The resulting coupled-channel interaction is iterated through the
Lippmann-Schwinger equation,
\begin{align}
T_V^{\beta'\beta}(z;p',p) &= V^{\beta'\beta}(p',p) +\sum_{\beta''}\int dq \, q^2 \, \nonumber \\
&
\hspace*{-0.50cm} \times V^{\beta'\beta''}(p',q) \frac{1}{z-E_{\beta''}(q)} T_V^{\beta''\beta}(z;q,p) \,,
\end{align}
using the matrix-inversion method~\cite{Machleidt:1003bo}, where $\beta$ labels the partial waves of the meson-baryon channels, $V_{\beta'\beta}$ is the full RGM potential (direct plus exchange kernels) and $E_{\beta''}(q)$ is the non-relativistic energy for momentum $q$ referred to the lowest threshold.
We denote by $T_V(E;p',p)$ the resulting
$T$ matrix, which contains all the meson-baryon rescattering generated by
the quark-model interaction.

\subsection{Coupling to bare three-quark states}\label{sec:bare}

The RGM interaction acts in the $t$ and $u$ channels. The coupling of the
meson-baryon system to compact three-quark states with the same quantum
numbers acts instead in the $s$ channel and has to be added explicitly.
Integrating out the three-quark space by means of a Feshbach
projection~\cite{Feshbach:1958nx}, one obtains an energy-dependent separable
potential,
\begin{equation}
\label{eq:Vpol}
V^{\rm pol}_{ij}(E;p',p) = \sum_{a}\frac{h_{ai}(p')\,h_{aj}(p)}{E-M_a},
\end{equation}
where $a$ runs over the bare states, $M_a$ are the bare masses and
$h_{ai}$ the vertices coupling the bare state $a$ to the meson-baryon
channel $i$.
Here we factorize them into a flavour coefficient fixed by $SU(3)$ symmetry and a Gaussian
regulator,
\begin{equation}
\label{eq:vertex}
h_{ai}(p) = \mathcal{C}_{ai}\,F(p), \qquad
F(p)=\exp\left(-\frac{p^2}{2\Lambda^2}\right),
\end{equation}
with a common range $\Lambda$ for all states and channels. The Gaussian
form is consistent with the leading term of the $^3P_0$ vertex for an
$S$-wave transition~\cite{Aguilar:2024odr}.

In the energy region of interest the relevant bare states are the
$J^P=\frac{1}{2}^-$ baryons of the first orbital excitation band, which
belong to the $\mathbf{70}$-plet of
$SU(6)$~\cite{Isgur:1978xj}. We include three states: two $\Lambda^*$
($I=0$), mixtures of the flavour singlet and octet, and one $\Sigma^*$
($I=1$) belonging to the octet,
\begin{align}
\ket{\Lambda^*_1} &= \cos\theta\,\ket{\mathbf{1}}+\sin\theta\,\ket{\mathbf{8}}, \nonumber\\
\ket{\Lambda^*_2} &= -\sin\theta\,\ket{\mathbf{1}}+\cos\theta\,\ket{\mathbf{8}}, \nonumber\\
\ket{\Sigma^*} &= \ket{\mathbf{8}}.
\end{align}
The spin-quartet octet, whose coupling to a pseudoscalar meson and a
ground-state baryon in $S$-wave requires flipping the spin of the
three-quark core, and the decuplet, located at higher energies, are not
included.

The singlet couples to the meson-baryon octets through the only invariant
${\rm Tr}(\Phi B)$, with a coupling constant $g_1$, while the octet couples
through the two invariants
$g_D{\rm Tr}(\bar R\{\Phi,B\})+g_F{\rm Tr}(\bar R[\Phi,B])$, where $\Phi$
and $B$ are the pseudoscalar-meson and baryon octet matrices and $R$ the
octet of resonances. We reparameterize $g_D=\alpha\,g_8$ and
$g_F=(1-\alpha)\,g_8$, with $\alpha=D/(D+F)$. The vertices of the three
bare states are then
\begin{align}
\mathcal{C}_{1i} &= g_1\cos\theta\,C^{(\mathbf{1})}_i+g_8\sin\theta\,C^{(\Lambda)}_i(\alpha), \nonumber\\
\mathcal{C}_{2i} &= -g_1\sin\theta\,C^{(\mathbf{1})}_i+g_8\cos\theta\,C^{(\Lambda)}_i(\alpha), \nonumber\\
\mathcal{C}_{3i} &= g_8\,C^{(\Sigma)}_i(\alpha),
\end{align}
with $C^{(\Lambda,\Sigma)}_i(\alpha)=\alpha\,C^{(\Lambda,\Sigma)}_{D,i}+(1-\alpha)\,C^{(\Lambda,\Sigma)}_{F,i}$.
The coefficients in the particle basis, with the phase convention customary
in coupled-channel studies of the $S=-1$
sector~\cite{Oset:1997it,deSwart:1963pdg}, are given in
Table~\ref{tab:su3}. They fulfil the orthogonality between the different
irreducible representations and the equality of the norms of the octet
couplings in the $I=0$ and $I=1$ sectors required by $SU(3)$ symmetry.
In this way, the coupling of the three bare states to the eight channels is
described by only four constants, $\{g_1,g_8,\alpha,\theta\}$, and the
range $\Lambda$. The three bare masses $M_1$, $M_2$ and $M_3$ are taken as free
parameters.

\begin{table}[t]
\caption{\label{tab:su3} Flavour coefficients of the bare states in the
particle basis. The $D$ and $F$ columns of the octet are combined as
$\alpha D+(1-\alpha)F$.}
\begin{tabular}{lccccc}
\hline\hline
 & $C^{(\mathbf{1})}$ & $C^{(\Lambda)}_D$ & $C^{(\Lambda)}_F$ &
   $C^{(\Sigma)}_D$ & $C^{(\Sigma)}_F$ \\
\hline
$\pi^0\Lambda$  & $0$ & $0$ & $0$ & $2/\sqrt6$ & $0$ \\
$\pi^0\Sigma^0$ & $1/\sqrt8$ & $2/\sqrt6$ & $0$ & $0$ & $0$ \\
$\pi^-\Sigma^+$ & $1/\sqrt8$ & $2/\sqrt6$ & $0$ & $0$ & $-\sqrt2$ \\
$\pi^+\Sigma^-$ & $1/\sqrt8$ & $2/\sqrt6$ & $0$ & $0$ & $+\sqrt2$ \\
$K^-p$          & $1/\sqrt8$ & $-1/\sqrt6$ & $-3/\sqrt6$ & $+1/\sqrt2$ & $-1/\sqrt2$ \\
$\bar K^0n$     & $1/\sqrt8$ & $-1/\sqrt6$ & $-3/\sqrt6$ & $-1/\sqrt2$ & $+1/\sqrt2$ \\
$\eta\Lambda$   & $1/\sqrt8$ & $-2/\sqrt6$ & $0$ & $0$ & $0$ \\
$\eta\Sigma^0$  & $0$ & $0$ & $0$ & $2/\sqrt6$ & $0$ \\
\hline\hline
\end{tabular}
\end{table}

\subsection{Contact terms}\label{sec:bg}

The quark-model interaction does not contain the short-range chiral
dynamics, encoded in the Weinberg-Tomozawa term, that can dominate the
low-energy meson-baryon interaction in chiral unitary
approaches~\cite{Oset:1997it,Oller:2000fj}. Its $SU(3)$ structure is
dominated by the singlet and octet irreducible representations. We account
for this possible missing short-range dynamics in a minimal way, by means of two
separable contact terms, one in each isospin sector,
\begin{align}
\label{eq:bg}
V^{\rm c}_{ij}(p',p)=\Big[&\lambda_1\,C^{(\Sigma)}_i(\alpha)\,C^{(\Sigma)}_j(\alpha)
+\nonumber\\
&+\lambda_0\,C^{(\mathbf 1)}_i\,C^{(\mathbf 1)}_j\Big]F(p')\,F(p).
\end{align}
The first one has the flavour structure of the $\Sigma$ octet and only
connects $I=1$ combinations, and the second one that of the flavour singlet,
which only connects $I=0$ combinations. They introduce two extra parameters,
$\lambda_1$ and $\lambda_0$.

\subsection{Dressed $T$ matrix}\label{sec:dressed}

Since the potential due to the coupling with the baryon spectrum, $V^{\rm pol}$, and the contact potential, $V^{\rm c}$, are separable, the full $T$ matrix can
be written in closed form in terms of $T_V$~\cite{Ortega:2012rs},
\begin{align}
\label{eq:Tfull}
T_{ij}(E;p',p) &= T_{V,ij}(E;p',p) \nonumber\\
&+ \sum_{a,b}\phi_{ai}(E;p')\left[\Delta^{-1}(E)\right]_{ab}\phi_{bj}(E;p),
\end{align}
where the vertices dressed by the quark-model interaction are
\begin{align}
\label{eq:phi}
\phi_{ai}(E;p)&=h_{ai}(p) \nonumber\\
&-2\sum_j\mu_j\int_0^\infty dq\,q^2\,
\frac{T_{V,ij}(E;p,q)\,h_{aj}(q)}{q^2-k_j^2-i0},
\end{align}
and
\begin{align}
\label{eq:Delta}
\Delta_{ab}(E) &= \Delta^{(0)}_a(E)\,\delta_{ab}+\mathcal{G}_{ab}(E), \nonumber\\
\mathcal{G}_{ab}(E) &= 2\sum_j\mu_j\int_0^\infty dq\,q^2\,
\frac{h_{aj}(q)\,\phi_{bj}(E;q)}{q^2-k_j^2-i0},
\end{align}
with $\Delta^{(0)}_a=E-M_a$ for the bare states and $\Delta^{(0)}=1/\lambda_{1,0}$
for the contact terms~\footnote{A constant separable potential is formally a pole term of
Eq.~\eqref{eq:Vpol} with a bare propagator $\lambda$ instead of
$(E-M_a)^{-1}$, so that each contact term is included as an additional row
of the matrix $\Delta$.}. Here $\mathcal{G}=-\Sigma(E)$ is, up to a sign, the
self-energy of the bare states.

The on-shell $S$ matrix is
\begin{equation}
\label{eq:S}
S_{ij}(E)=\delta_{ij}-2\pi i\sqrt{\mu_i\mu_jk_ik_j}\;T_{ij}(E;k_i,k_j),
\end{equation}
as in Ref.~\cite{Conde-Correa:2024qzh}, and the $S$-wave cross sections are
\begin{equation}
\label{eq:sigma}
\sigma_{i\to j}(E)=\frac{\pi}{k_i^2}\left|\delta_{ij}-S_{ij}(E)\right|^2,
\end{equation}
with $\sigma_{i\to j}=0$ when the final channel is closed.

Poles of the full $T$ matrix are found in the complex energy plane at $\bar E = M_r - i\Gamma_r/2$. Each channel defines two Riemann sheets: the first (physical) sheet, $0\le\arg(k_\alpha)<\pi$, and the second (unphysical) sheet, $\pi\le\arg(k_\alpha)<2\pi$. We label the sheet on which a pole lies by a string of letters, one per channel and ordered by increasing threshold, with $p$ ($u$) denoting the physical (unphysical) sheet of that channel.

\subsection{Threshold observables}\label{sec:threshold}

The ratios between the $K^-p$ capture rates at rest are computed from the
amplitude at the $K^-p$ threshold, with rates
$r_j\propto\mu_jk_j|T_{K^-p,j}|^2$.
The experimental values used in this work are~\cite{Tovee:1971ga,Nowak:1978au,Oset:1997it},

\begin{align}
\label{eq:ratios}
\gamma &= \frac{r_{\pi^+\Sigma^-}}{r_{\pi^-\Sigma^+}}=2.36\pm0.04, \nonumber \\
R_n &= \frac{r_{\pi^0\Lambda}}{r_{\pi^0\Lambda}+r_{\pi^0\Sigma^0}}=0.189\pm0.015, \nonumber\\
R_c &= \frac{r_{\pi^+\Sigma^-}+r_{\pi^-\Sigma^+}}
{r_{\pi^+\Sigma^-}+r_{\pi^-\Sigma^+}+r_{\pi^0\Sigma^0}+r_{\pi^0\Lambda}}=0.664\pm 0.011.
\end{align}

The scattering amplitude is $f=(S-1)/(2ik)=-\pi\mu T$, and we define the
$K^-p$ scattering length with the convention customary in $\bar KN$ studies,
$f(0)=a$,
\begin{equation}
a_{K^-p}=-\pi\,\mu_{K^-p}\,T_{K^-p,K^-p}(E\to E_{\rm th}),
\end{equation}
so that ${\rm Re}\,a_{K^-p}<0$ signals a quasi-bound $\bar KN$ state below threshold.
The shift and width of the $1s$ level of kaonic hydrogen are obtained with the improved, summed-up
Deser formula~\cite{Deser:1954vq,Shevchenko2022},
\begin{equation}
\label{eq:deser}
\varepsilon_{1s}+\frac{i}{2}\Gamma_{1s}=\frac{2\alpha^3\mu_{K^-p}^2\,a_{K^-p}}
{1+2\alpha\,\mu_{K^-p}\,(\ln\alpha-1)\,a_{K^-p}},
\end{equation}
with $\alpha$ the fine-structure
constant. This is the form used by SIDDHARTA-2~\cite{Bazzi:2026zmc} to relate their measurement to
the scattering length, which obtained the values
$\varepsilon_{1s}=-303.0\pm17.0\pm2.5$ eV and $\Gamma_{1s}=607\pm62\pm6$ eV, with statistical and
systematic errors added in quadrature.

\subsection{Photoproduction line shapes}\label{sec:clas}

The CLAS Collaboration measured the $\pi\Sigma$ invariant mass distributions
in the reaction $\gamma p\to K^+\pi\Sigma$ for the three charge
states~\cite{CLAS:2013rjt}. We describe them assuming that the photon produces
the bare states with complex strengths $c_a$, which then propagate
and decay into the channel $j$ through the dressed vertex. The production
amplitude has the same structure as the pole part of
Eq.~\eqref{eq:Tfull}, with the initial vertex replaced by $c_a$,
\begin{equation}
\label{eq:prod}
A_j(m)=\sum_{a,b}c_a\left[\Delta^{-1}(m)\right]_{ab}\phi_{bj}(m;k_j),
\end{equation}
where $m$ is the $\pi\Sigma$ invariant mass. The
distribution is
\begin{equation}
\label{eq:dsdm}
\frac{d\sigma_j}{dm}={\cal N}\left\langle
\frac{p_{K^+}(W,m)}{p_\gamma(W)\,W^2}\right\rangle_W\mu_jk_j|A_j(m)|^2,
\end{equation}
averaged over the energy bin $W=2.05$--$2.15$ GeV and convoluted with a
Gaussian resolution of $6$ MeV. The global phase is fixed by $c_1=1$,
$c_2$ and $c_3$ are complex free parameters. The global normalization
${\cal N}\geq0$ is evaluated analytically at each step of the fit.

\subsection{Femtoscopic correlation function}\label{sec:femto}

The $K^-p$ correlation function measured by ALICE in pp collisions at
$\sqrt s=13$ TeV~\cite{ALICE:2022yyh} is described with the coupled-channel
extension of the Koonin-Pratt
formula~\cite{Haidenbauer:2018jvl,Kamiya:2019uiw},
\begin{align}
\label{eq:KP}
C(k^*) &= N\Big[C_{K^-p}(k^*)+\sum_{j\neq K^-p}\omega_j\,C_j(k^*)\Big],
\nonumber\\
C_j(k^*) &= \int d^3r\,S_j(r)\left|\psi_j(k^*,r)\right|^2,
\end{align}
where $k^*$ is the relative momentum of the $K^-p$ pair, $\psi_j$ is the
component in channel $j$ of the scattering wave function whose asymptotic
state is the measured $K^-p$ pair, $S_j(r)$ is the emitting source of the
pair $j$ and $\omega_j$ is the conversion weight, proportional to the
number of produced pairs in channel $j$. Only open channels contribute.
Since only the $S$-wave is modified by the strong interaction, the elastic
term is written as
\begin{align}
C_{K^-p}(k^*)&=1 \nonumber\\
&+\int d^3r\,S(r)\left[|\psi_{K^-p}(k^*,r)|^2-j_0^2(k^*r)\right],
\end{align}
and the $S$-wave components are obtained from the half-off-shell $T$ matrix,
\begin{align}
\label{eq:psi}
\psi_i(r)&=\delta_{i,K^-p}\,u^{(i)}(k^*,r) \nonumber\\
&-2\mu_i\int_0^\infty dq\,q^2\,
\frac{u^{(i)}(q,r)\,T_{i,K^-p}(E;q,k^*)}{q^2-k_i^2-i0},
\end{align}
where, for the charged channels ($K^-p$, $\pi^-\Sigma^+$, $\pi^+\Sigma^-$) the free radial
wave is replaced by the regular Coulomb function,
$u^{(i)}(q,r)=F_0(\eta_q,qr)/(qr)$ with $\eta_q=z_1z_2\,\alpha\,\mu_i/q$,
while $u^{(i)}=j_0$ for the neutral ones. This way we include the effect of Coulomb interactions
without modifying the strong amplitude, in the so-called distorted-wave approximation.

The employed source is a Gaussian,
\begin{equation}
S(r)=\frac{1}{(4\pi R^2)^{3/2}}\exp\left(-\frac{r^2}{4R^2}\right),
\end{equation}
with radius $R$ for the $\bar KN$ channels and $R'=1.139\times R$ for the
$\pi Y$ channels, which is the ratio of the effective radii obtained by
ALICE for both kinds of pairs from a common core radius and different
resonance halos~\cite{ALICE:2022yyh,ALICE:2020ibs}. The radius is constrained
with a Gaussian prior given by the ALICE effective radius for pp
collisions at $13$ TeV, $r_{\rm eff}(\bar K^0n)=1.08\pm0.04\pm0.18$ fm,
with the statistical and systematic errors added in quadrature.

For the conversion weights we follow the ALICE
analysis~\cite{ALICE:2022yyh}, $\omega_j=\alpha_j\,\omega_j^{\rm prod}$, with the
production weights obtained from the statistical hadronization model for
pp collisions at $13$ TeV: $\omega^{\rm prod}=0.97$ for $\bar K^0n$,
$1.37$--$1.42$ for the three $\pi\Sigma$ channels and $1.96$ for
$\pi^0\Lambda$. As in Ref.~\cite{ALICE:2022yyh}, the scaling factors
$\alpha_{\bar K^0n}$ and $\alpha_{\pi\Sigma}$ (common to the three
$\pi\Sigma$ channels) are left free, while $\alpha_{\pi^0\Lambda}=1$. These
factors measure how much the contribution of each inelastic channel has to
be rescaled with respect to the one predicted by the model: $\alpha_j=1$
indicates that the coupling of channel $j$ to $K^-p$ is correctly described.
With the Kyoto chiral model, ALICE obtains $\alpha_{\pi\Sigma}\approx1$ and
$\alpha_{\bar K^0n}\approx2$ for small sources~\cite{ALICE:2022yyh}. Since
Eq.~\eqref{eq:KP} is linear in $N$, $N\alpha_{\bar K^0n}$ and
$N\alpha_{\pi\Sigma}$, these coefficients are obtained at each step of the
fit by a non-negative linear least-squares fit.

For the fit, we
use the range $k^*\leq200$ MeV/c, which avoids the structure of the
$\Lambda(1520)$ at $k^*\approx243$ MeV/c.

\section{Fitting procedure}\label{sec:fit}

The data included in the fit are summarized in Table~\ref{tab:data}. The
$K^-p$ cross sections into the six channels open at low energies are taken
from Refs.~\cite{Humphrey:1962zz,Sakitt:1965kh,Watson:1963zz,PhysRevD.14.13,Ciborowski:1982et,Evans:1983hz,Mast:1974sx,Kim:1965zzd,Bangerter:1980px},
and restricted to $p_{\rm lab}\leq300$ MeV/c ($\sqrt s\lesssim1486$ MeV), the
region dominated by the $S$-wave, which also keeps the fit away from the
$\Lambda(1520)$, a $D$-wave resonance not included in the model. For the same
reason the CLAS distributions are restricted to $m\leq1460$ MeV. The
$K^-p\to\eta\Lambda$ cross section measured by the Crystal Ball
Collaboration~\cite{CrystalBall:2001uhc} covers the first $\sim20$ MeV above the
$\eta\Lambda$ threshold ($p_{\rm lab}=723$--$770$ MeV/c, $\sqrt s=1664$--$1685$
MeV), where it is dominated by the $S$-wave $\Lambda(1670)$ resonance.

\begin{table}[t]
\caption{\label{tab:data} Data included in the fit.}
\begin{tabular}{llr}
\hline\hline
Observable & Selection & Points \\
\hline
$\sigma(K^-p\to K^-p)$          & $p_{\rm lab}\leq300$ MeV/c & 57 \\
$\sigma(K^-p\to\bar K^0n)$      & $p_{\rm lab}\leq300$ MeV/c & 48 \\
$\sigma(K^-p\to\pi^-\Sigma^+)$  & $p_{\rm lab}\leq300$ MeV/c & 20 \\
$\sigma(K^-p\to\pi^+\Sigma^-)$  & $p_{\rm lab}\leq300$ MeV/c & 20 \\
$\sigma(K^-p\to\pi^0\Sigma^0)$  & $p_{\rm lab}\leq300$ MeV/c & 9 \\
$\sigma(K^-p\to\pi^0\Lambda)$   & $p_{\rm lab}\leq300$ MeV/c & 9 \\
$\sigma(K^-p\to\eta\Lambda)$~\cite{CrystalBall:2001uhc} & $700\leq p_{\rm lab}\leq800$ MeV/c & 17 \\
$\gamma$, $R_c$, $R_n$~\cite{Tovee:1971ga,Nowak:1978au} & threshold & 3 \\
$\varepsilon_{1s}$, $\Gamma_{1s}$~\cite{Bazzi:2026zmc} & threshold & 2 \\
$d\sigma/dm$ (CLAS)~\cite{CLAS:2013rjt} & $m\leq1460$ MeV & 72 \\
$C(k^*)$ (ALICE)~\cite{ALICE:2022yyh}   & $k^*\leq200$ MeV/c & 20 \\
Prior on $R$                        & --- & 1 \\
\hline
Total & & 278 \\
\hline\hline
\end{tabular}
\end{table}

The minimized function is the sum of the contributions of each data block,
\begin{equation}
\chi^2=\chi^2_\sigma+\chi^2_{\rm th}+\chi^2_{\rm CLAS}+\chi^2_C+\chi^2_R,
\end{equation}
where $\chi^2_\sigma$ is the minimized function for the $K^-p$ cross sections,
$\chi^2_{\rm th}$ for the threshold observables, $\chi^2_{\rm CLAS}$ for the CLAS photoproduction line shapes, $\chi^2_C$ for the femtoscopic correlation function and $\chi^2_R=[(R-1.08~{\rm fm})/0.184~{\rm fm}]^2$ is the prior on the
source radius. The free parameters are the couplings $\{g_1,g_8,\alpha,\theta\}$,
the bare masses $\{M_1,M_2,M_3\}$, the range $\Lambda$, the contact strengths
$\{\lambda_1,\lambda_0\}$, the source radius $R$ and the two complex
production strengths $c_2$ and $c_3$, fifteen real parameters in total. The
linear parameters, namely the CLAS normalization ${\cal N}$ and the coefficients
$N$, $N\alpha_{\bar K^0n}$ and $N\alpha_{\pi\Sigma}$ of the correlation
function, are evaluated analytically and subtracted from the number of
degrees of freedom, $n_{\rm dof}=278-15-4=259$.

The minimization is performed with the \textsc{Migrad} algorithm of
\textsc{Minuit}~\cite{James:1975dr}, through its Python interface
\texttt{iminuit}~\cite{iminuit}, and the covariance matrix is obtained with
\textsc{Hesse}.

Since $\chi^2/n_{\rm dof}>1$, the \textsc{Hesse} errors are multiplied by
the scale factor $S=\sqrt{\chi^2/n_{\rm dof}}$. The uncertainty bands in
the figures are obtained by sampling the parameters with the covariance
matrix scaled by $S^2$ and taking, at each energy, the central $68\%$ of the
curves. The uncertainties of the coefficients $N$,
$\alpha_{\bar K^0n}$ and $\alpha_{\pi\Sigma}$ are estimated from the spread of
their values over the sampled parameter sets. The uncertainties of the pole
positions are obtained by displacing the parameters by $\pm1\sigma$ along
each eigenvector of the scaled covariance matrix and adding in quadrature the resulting half-differences.
Upper and lower errors are given separately when they are
asymmetric.

\section{Results}\label{sec:results}

\subsection{Fit parameters}

The parameters of the fit are given in Table~\ref{tab:params} and the contribution of each data block to the
$\chi^2$ in Table~\ref{tab:blocks}, with a total $\chi^2/n_{\rm dof}=681.4/259=2.63$.
The cross sections into the inelastic channels, the CLAS distributions and the correlation function are described
with $\chi^2/N$ between $0.4$ and $2.4$; the largest contributions per point
come from the threshold observables and the $\eta\Lambda$ cross section,
discussed below.

\begin{table}[t]
\caption{\label{tab:params} Parameters of the fit, with \textsc{Hesse}
errors multiplied by the scale factor $S=1.62$. The coefficient
$\alpha_{\bar K^0n}$ lies at the boundary of the allowed region.}
\begin{tabular}{lc}
\hline\hline
Parameter & Value \\
\hline
$g_1$ [$10^{-3}$ MeV$^{-1/2}$] & $75\pm8$ \\
$g_8$ [$10^{-3}$ MeV$^{-1/2}$] & $14.8\pm2.9$ \\
$\alpha$                       & $0.632\pm0.008$ \\
$\theta$ [rad]                 & $-0.069\pm0.028$ \\
$M_1$ [MeV]                    & $1505\pm11$ \\
$M_2$ [MeV]                    & $1711\pm26$ \\
$M_3$ [MeV]                    & $1599\pm47$ \\
$\Lambda$ [MeV]                & $245\pm5$ \\
$\lambda_1$ [GeV$^{-2}$]       & $15.0\pm0.6$ \\
$\lambda_0$ [GeV$^{-2}$]       & $24\pm7$ \\
$R$ [fm]                       & $0.87\pm0.08$ \\
\hline
$c_2$ & $(-1.51\pm0.45)+i\,(1.38\pm0.39)$ \\
$c_3$ & $(0.42\pm0.21)+i\,(-1.40\pm0.45)$ \\
\hline
$N$                    & $1.13\pm0.07$ \\
$\alpha_{\bar K^0n}$   & $0\;(<0.04)$ \\
$\alpha_{\pi\Sigma}$   & $2.4\pm1.2$ \\
\hline\hline
\end{tabular}
\end{table}

\begin{table}[t]
\caption{\label{tab:blocks} Contributions to the $\chi^2$ of the fit.}
\begin{tabular}{lrrr}
\hline\hline
Block & $\chi^2$ & $N$ & $\chi^2/N$ \\
\hline
$K^-p\to K^-p$            & 137.0 & 57 & 2.40 \\
$K^-p\to\bar K^0n$        & 95.8  & 48 & 2.00 \\
$K^-p\to\pi^-\Sigma^+$    & 45.2  & 20 & 2.26 \\
$K^-p\to\pi^+\Sigma^-$    & 48.3  & 20 & 2.42 \\
$K^-p\to\pi^0\Sigma^0$    & 3.4   & 9  & 0.38 \\
$K^-p\to\pi^0\Lambda$     & 16.7  & 9  & 1.85 \\
$K^-p\to\eta\Lambda$      & 86.2  & 17 & 5.07 \\
Threshold                 & 73.5  & 5  & 14.7 \\
CLAS $\pi\Sigma$          & 163.2 & 72 & 2.27 \\
Correlation function      & 10.9  & 20 & 0.54 \\
Prior on $R$              & 1.3   & 1  & 1.31 \\
\hline
Total                     & 681.4 & 278 & \\
\hline\hline
\end{tabular}
\end{table}

The coupling to the bare states is dominated by the flavour singlet,
$g_1\simeq5g_8$, with a small singlet-octet mixing. Both contact terms are
repulsive, $\lambda_1=15.0\pm0.6$ GeV$^{-2}$ and $\lambda_0=24\pm7$
GeV$^{-2}$. The repulsion in the singlet channel is at variance with the
attraction of the Weinberg-Tomozawa term in that representation; in this
work, the isoscalar attraction near the $\bar KN$ threshold is provided by
the coupling to the lowest $\Lambda^*$ state, whose singlet coupling is
large, and by the quark-model interaction.

\subsection{Bare masses}

Table~\ref{tab:bare} compares the bare masses obtained in the fit with the
predictions of three quark models of the strange baryon
spectrum~\cite{Isgur:1978xj,Capstick:1986ter,Santopinto:2014opa}.
The lowest $\Lambda^*$ state, $M_1=1505\pm11$ MeV, lies between the
Isgur-Karl and Capstick-Isgur predictions, about $70$ MeV above the
$\bar KN$ threshold; its coupling to the meson-baryon channels generates the
$\Lambda(1405)$ as a $\bar KN$ quasi-bound state, while the bare state itself
ends up in the $\Lambda(1670)$ region (Sec.~\ref{sec:poles}). The bare $\Sigma^*$,
$M_3=1599\pm47$ MeV, is somewhat below, but compatible with, the
quark-model range, while the second $\Lambda^*$, $M_2=1711\pm26$ MeV, lies
$60$--$100$ MeV above the quark-model predictions. The last two states are
weakly coupled and their masses are only loosely determined by the data.

\begin{table}[t]
\caption{\label{tab:bare} Bare masses (in MeV) of the $\Lambda^*_1$ ($M_1$),
$\Lambda^*_2$ ($M_2$) and $\Sigma^*$ ($M_3$) states obtained in the fit,
compared with the predictions of three quark models.}
\begin{tabular}{lccc}
\hline\hline
 & $M_1$ & $M_2$ & $M_3$ \\
\hline
This work                                       & $1505\pm11$ & $1711\pm26$ & $1599\pm47$ \\
Isgur-Karl~\cite{Isgur:1978xj}                 & 1490 & 1650 & 1650 \\
Capstick-Isgur~\cite{Capstick:1986ter}         & 1550 & 1615 & 1630 \\
Santopinto-Ferretti~\cite{Santopinto:2014opa} & 1431 & 1650 & 1753 \\
\hline\hline
\end{tabular}
\end{table}

\subsection{Cross sections}

\begin{figure*}[t]
\begin{center}
\figfile{0.32\textwidth}{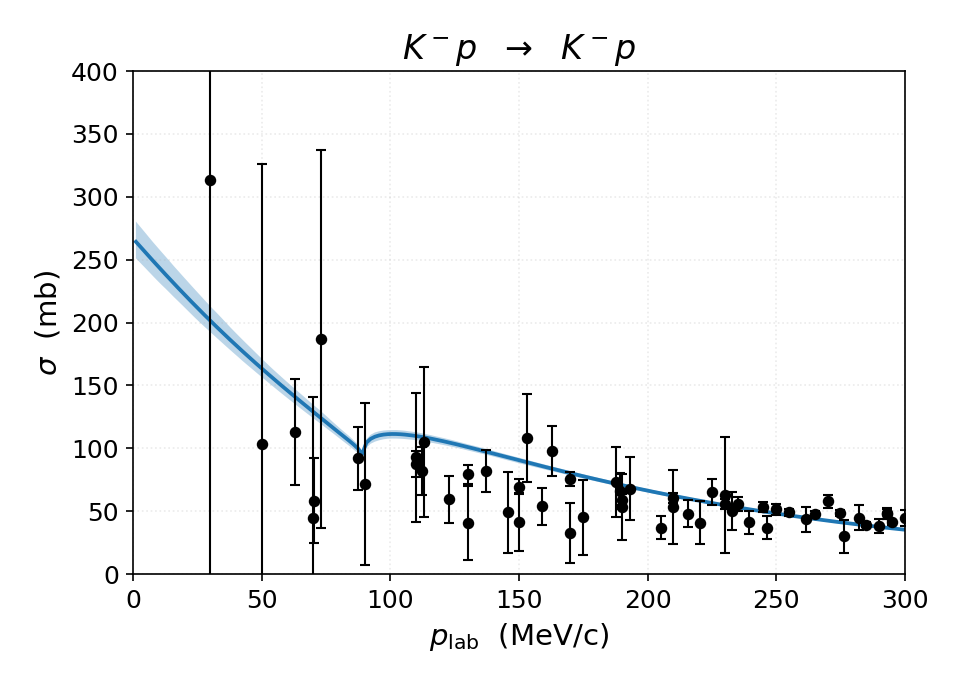}\hfill
\figfile{0.32\textwidth}{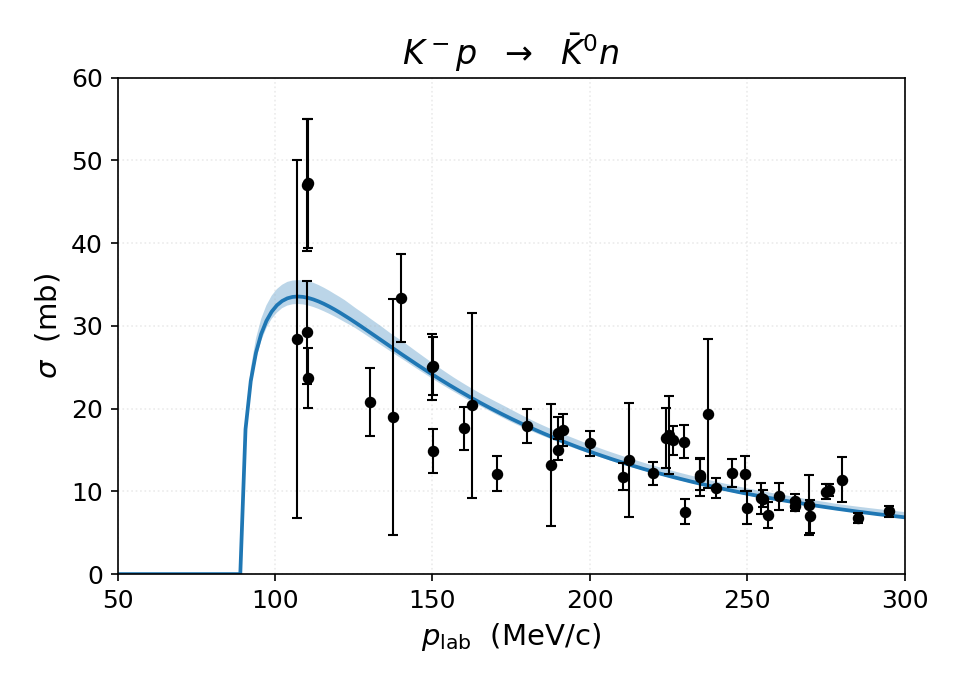}\hfill
\figfile{0.32\textwidth}{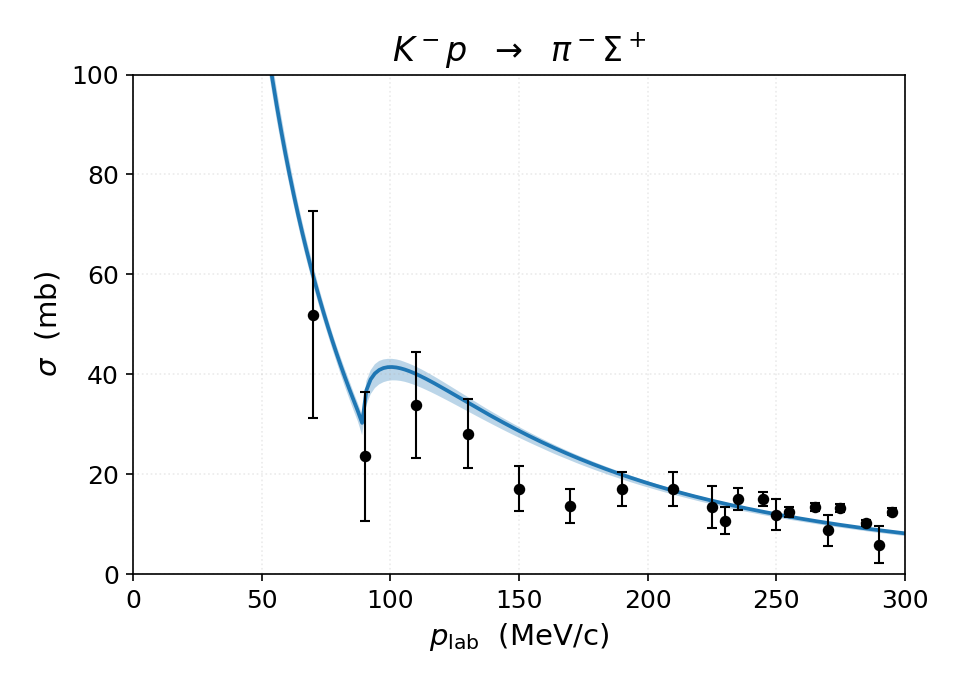}\\[4pt]
\figfile{0.32\textwidth}{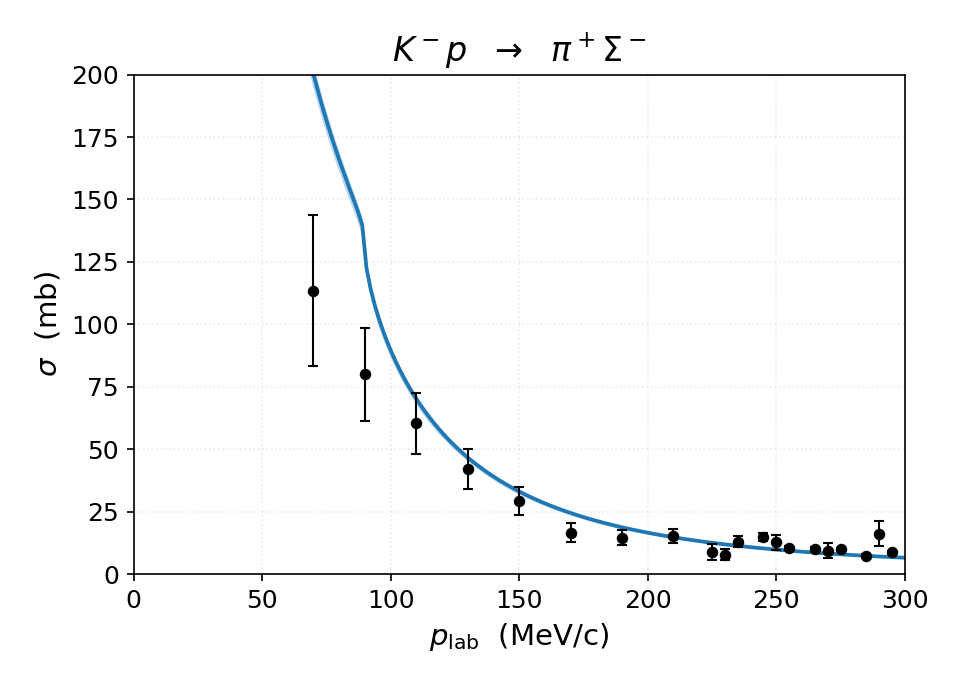}\hfill
\figfile{0.32\textwidth}{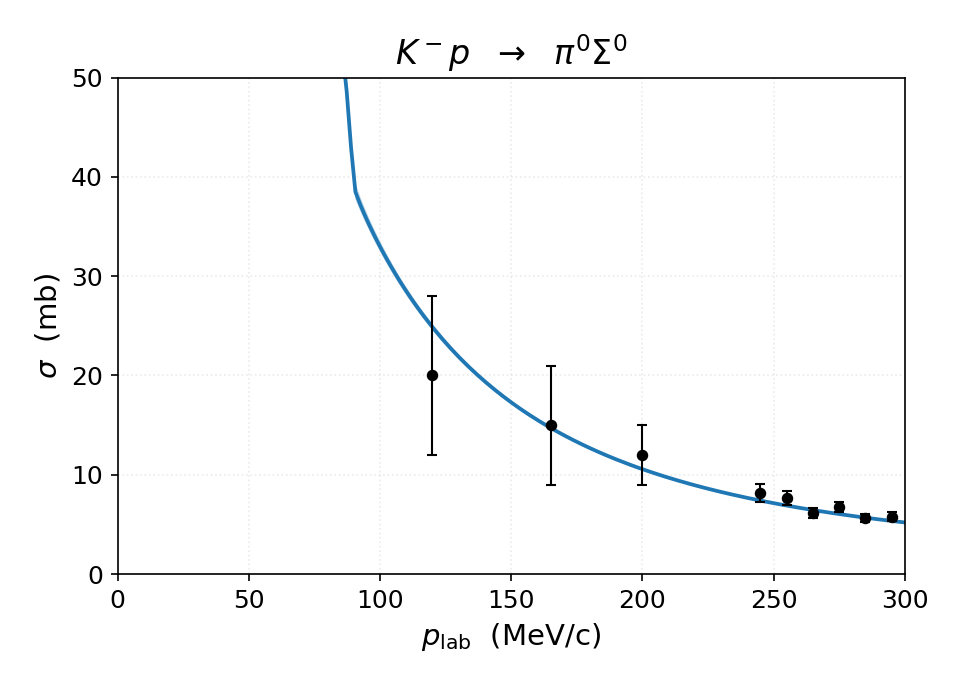}\hfill
\figfile{0.32\textwidth}{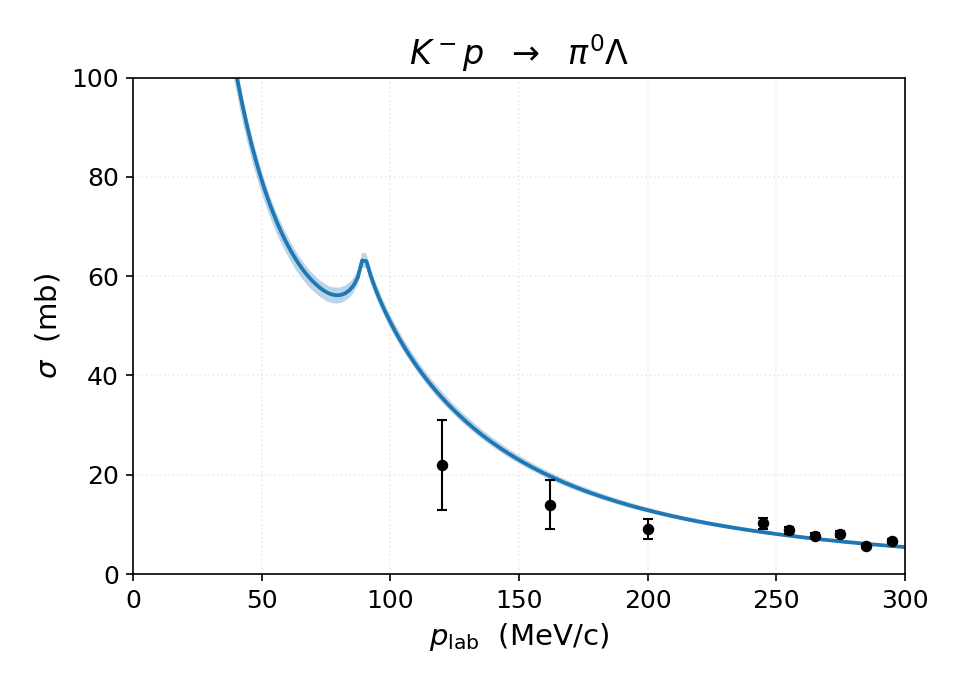}\\[4pt]
\figfile{0.32\textwidth}{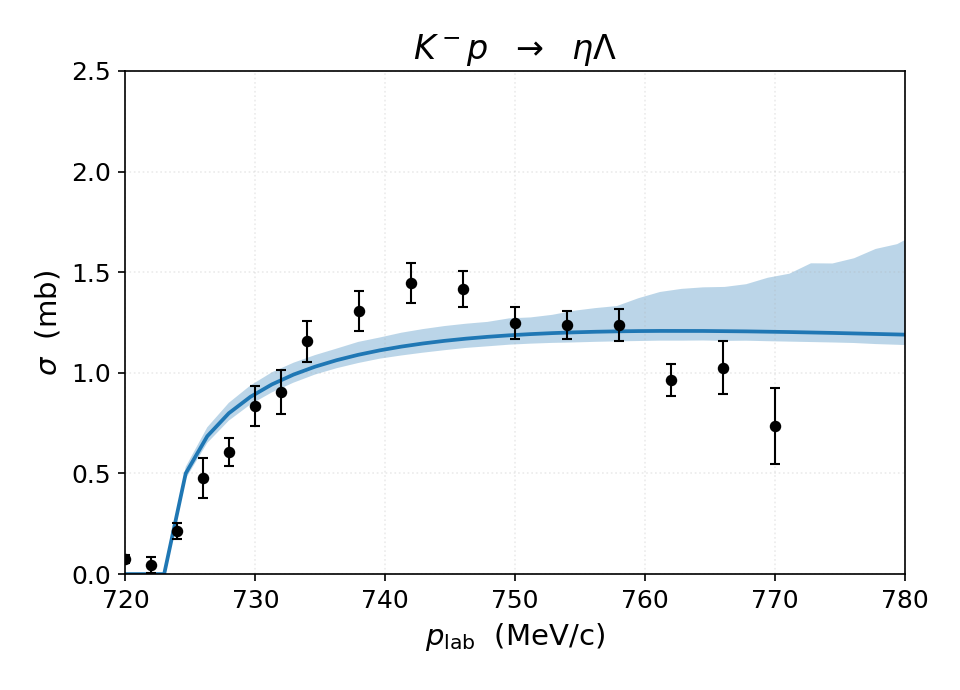}
\caption{\label{fig:xsec} $K^-p\to K^-p$, $\bar K^0n$, $\pi^-\Sigma^+$
(upper row), $\pi^+\Sigma^-$, $\pi^0\Sigma^0$, $\pi^0\Lambda$ (middle row)
and $\eta\Lambda$ (lower row) cross sections as a function of
$p_{\rm lab}$, compared to the experimental data~\cite{Humphrey:1962zz,Sakitt:1965kh,Watson:1963zz,PhysRevD.14.13,Ciborowski:1982et,Evans:1983hz,Mast:1974sx,Kim:1965zzd,Bangerter:1980px,CrystalBall:2001uhc}. The band shows the $68\%$
uncertainty of the fit.}
\end{center}
\end{figure*}

The $K^-p$ cross sections are shown in Fig.~\ref{fig:xsec}. The elastic and
charge-exchange cross sections, as well as the $\pi\Sigma$ channels, are well
described in the whole fitted range, including the cusps at the $\bar K^0n$
threshold ($p_{\rm lab}\simeq89$ MeV/c). The elastic data present a large
dispersion among the different experiments, which is the origin of their
$\chi^2/N\simeq2.4$. In the $\pi^0\Lambda$ channel the model overestimates the
three older data points between $120$ and $200$ MeV/c, which carry large
errors, while the recent data above $245$ MeV/c are well reproduced. The
steep rise of the $\eta\Lambda$ cross section at threshold, driven by the
$\Lambda(1670)$, is reproduced, but not its decrease above the maximum,
which accounts for most of the $\chi^2$ of this block. The same
feature is found in the next-to-leading order chiral analysis of
Ref.~\cite{Xie:2026hpp}, whose $\eta\Lambda$ cross section also keeps
increasing above the maximum, a behaviour that is improved at
next-to-next-to-leading order~\cite{Lu:2022hwm}.

\subsection{Threshold observables}

The threshold observables are compared with the experimental values in
Table~\ref{tab:threshold}. The model gives $a_{K^-p}=(-0.61\pm0.07)+i(1.32\pm0.05)$ fm.
As a comparison, the scattering length
extracted by SIDDHARTA-2~\cite{Bazzi:2026zmc} is $a_{K^-p}=(-0.715\pm0.054)+i(0.905\pm0.091)$ fm.
The negative real part reflects the quasi-bound $\bar KN$
state below threshold. The kaonic hydrogen shift and the ratios $\gamma$
and $R_c$ are well reproduced. The width of the $1s$ level is too large by
$4\sigma$: the imaginary part of the scattering length is larger than the
one extracted by SIDDHARTA-2, i.e., the absorption $K^-p\to\pi Y$ at threshold is
too strong. The largest tension is in $R_n$, the fraction of $\pi^0\Lambda$
among the neutral final states, which exceeds the experimental value by
$5.4\sigma$.

\begin{table}[t]
\caption{\label{tab:threshold} Threshold observables of the fit compared
with the experimental values. The uncertainties of the model are propagated
from those of the fit parameters, and the pull is defined as
$(X_{\rm model}-X_{\rm exp})/\sqrt{\sigma_{\rm model}^2+\sigma_{\rm exp}^2}$.}
\begin{tabular}{lccc}
\hline\hline
Observable & Model & Exp.  & Pull  \\
\hline
$\gamma$~\cite{Tovee:1971ga,Nowak:1978au}  & $2.37\pm0.11$  & $2.36 \pm 0.04$  & $+0.1\sigma$ \\
$R_c$~\cite{Tovee:1971ga,Nowak:1978au}     & $0.654\pm0.004$  & $0.664 \pm 0.011$ & $-0.9\sigma$ \\
$R_n$~\cite{Tovee:1971ga,Nowak:1978au}     & $0.296\pm0.013$  & $0.189 \pm 0.015$ & $+5.4\sigma$ \\
$\varepsilon_{1s}$ [eV]~\cite{Bazzi:2026zmc} & $-309\pm21$ & $-303 \pm 17$ & $-0.2\sigma$ \\
$\Gamma_{1s}$ [eV]~\cite{Bazzi:2026zmc}      & $894\pm37$ & $607 \pm 62$ & $+4.0\sigma$ \\
\hline\hline
\end{tabular}
\end{table}

\subsection{Photoproduction line shapes}

\begin{figure*}[t]
\begin{center}
\figfile{0.95\textwidth}{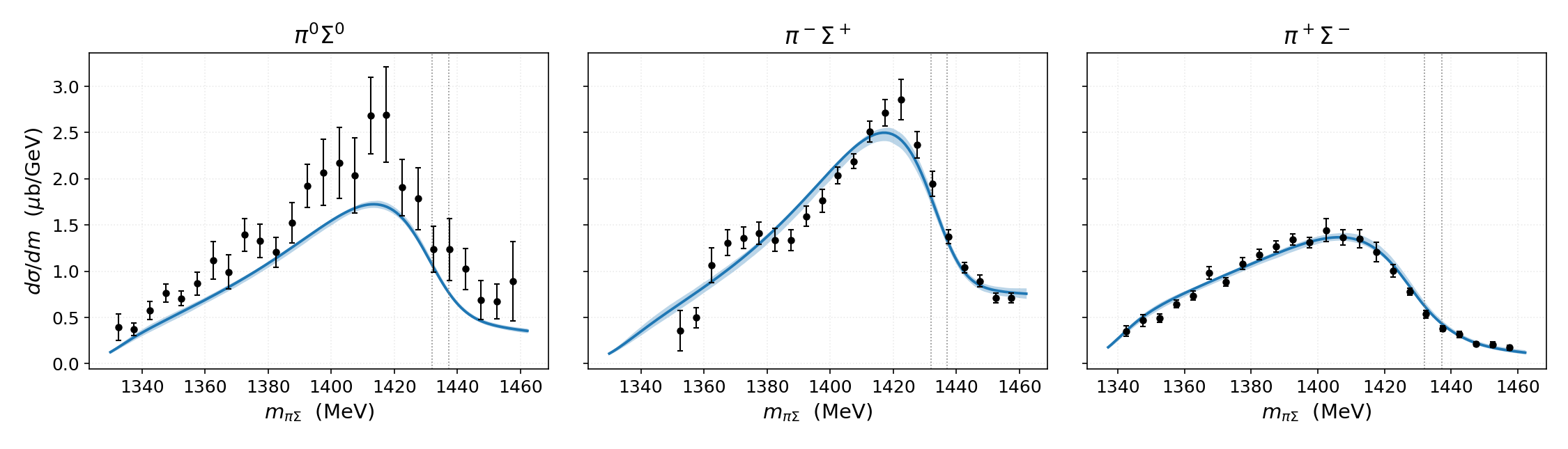}
\caption{\label{fig:clas} $\pi\Sigma$ invariant mass distributions in
$\gamma p\to K^+\pi\Sigma$ at $W=2.05$--$2.15$ GeV, compared with the data measured by
CLAS~\cite{CLAS:2013rjt}. The vertical lines indicate the
$K^-p$ and $\bar K^0n$ thresholds. The band shows the $68\%$
uncertainty of the fit.}
\end{center}
\end{figure*}

The CLAS $\pi\Sigma$ distributions are shown in Fig.~\ref{fig:clas}. The
charged channels, $\pi^-\Sigma^+$ and $\pi^+\Sigma^-$, are very well
reproduced, including the different position and shape of their maxima,
which result from the interference between the isoscalar and isovector
amplitudes. With a common normalization for the three channels, the maximum
of the $\pi^0\Sigma^0$ distribution, a pure $I=0$ (plus a negligible $I=2$)
final state, is underestimated by $\sim35\%$.

\subsection{Femtoscopy}

\begin{figure}[t]
\begin{center}
\figfile{0.48\textwidth}{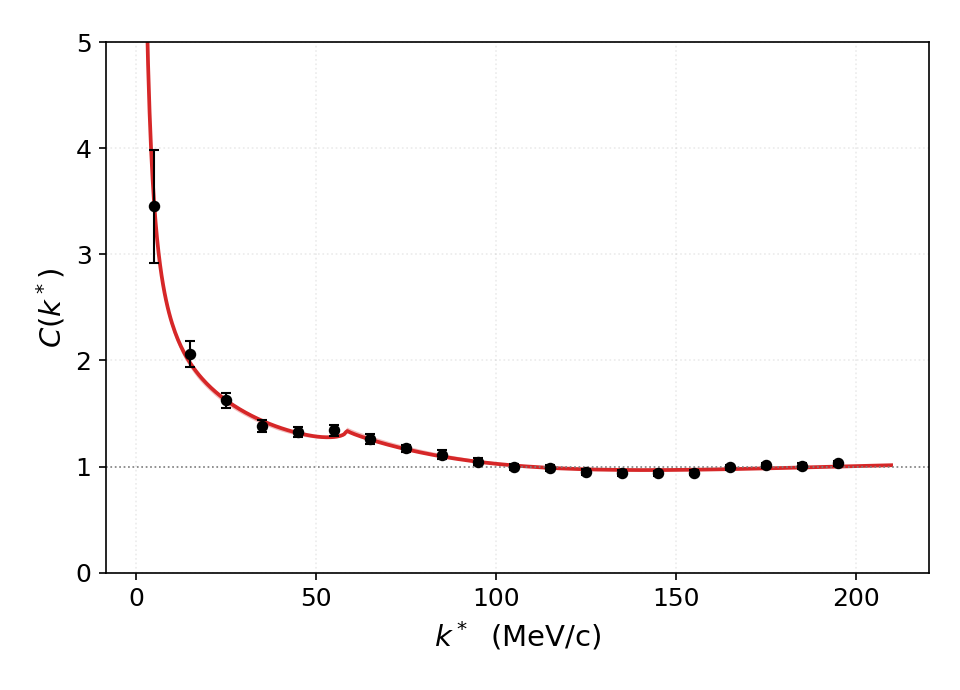}
\caption{\label{fig:cf} Theoretical $K^-p$ correlation function in pp collisions at
$\sqrt s=13$ TeV compared to the data measured by ALICE~\cite{ALICE:2022yyh}.
The model incorporates Coulomb interactions. The band shows the $68\%$ uncertainty.}
\end{center}
\end{figure}

The $K^-p$ correlation function is shown in Fig.~\ref{fig:cf}.
The data are described with $\chi^2/N=0.54$. The
source radius, $R=0.87\pm0.08$ fm, is somewhat smaller than, but compatible
with, the effective radius of the $\bar KN$ source estimated by ALICE,
$r_{\rm eff}=1.08\pm0.04\pm0.18$ fm~\cite{ALICE:2022yyh}.

The conversion factors are $\alpha_{\pi\Sigma}=2.4\pm1.2$, compatible with
unity, and $\alpha_{\bar K^0n}=0$, at the boundary of the allowed region,
with an upper limit of about $0.04$.
The reason is that the cusp of the correlation function at the $\bar K^0n$ threshold, $k^*\simeq58$ MeV/c, is already generated by the elastic $K^-p$ component through the threshold behaviour of the $K^-p$ wave function, while the $\bar K^0n$ contribution with the production weights of ALICE would add a step of about $0.28$ at threshold, much larger than the one observed. The fit suppresses this contribution and compensates the missing strength with the smooth $\pi\Sigma$ contribution, $\alpha_{\pi\Sigma}=2.4$, and a normalization $N=1.13$.
This is different from the analysis of ALICE with
the Kyoto chiral model, which requires $\alpha_{\bar K^0n}\approx2$ to
reproduce the cusp~\cite{ALICE:2022yyh}.

The same issue appears in a recent off-shell chiral analysis at
next-to-leading order~\cite{Xie:2026hpp}: with the production weights of
ALICE, the fit to the correlation function yields an unphysically small
source, $R\approx0.75$--$0.83$ fm, because the $K^-p\leftrightarrow\bar K^0n$
conversion of the chiral amplitude is too weak to produce the cusp, and a
radius of about $1$ fm is recovered only when the $\bar K^0n$ weight is
increased by a factor $2$--$3$. In our model the situation is the opposite:
the cusp is generated by the elastic channel and the $\bar K^0n$ weight is
driven to zero. The correlation function is thus sensitive to the strength
of the conversion between the $\bar KN$ channels near threshold. At the
same time, the source radius, the channel weights and the off-shell
structure of the wave functions are strongly
correlated~\cite{Xie:2026hpp}, and the source cannot be regarded as
completely independent of the interaction~\cite{Epelbaum:2025aan,Molina:2025lzw},
so that the values of $R$ and $\alpha_j$ extracted here, as those of other
analyses, carry a model dependence that is not included in their
uncertainties.

\subsection{Poles of the amplitude}\label{sec:poles}

The poles of the full amplitude (including the quark-model interaction, the coupling with bare states and the contact interactions) are
located in the complex energy plane on the Riemann sheet closest to the
physical region at each energy, as poles of the scattering matrix. As mentioned in Sec.~\ref{sec:dressed}, we denote the sheets
by the sign of ${\rm Im}\,k$ in the eight channels, ordered by their threshold value, with $p$ for the physical and $u$ for the
unphysical sheet. The isospin of each pole is identified from its couplings
to the different charge states, obtained from the residues of the
amplitude.

\begin{figure*}[t]
\begin{center}
\figfile{0.85\textwidth}{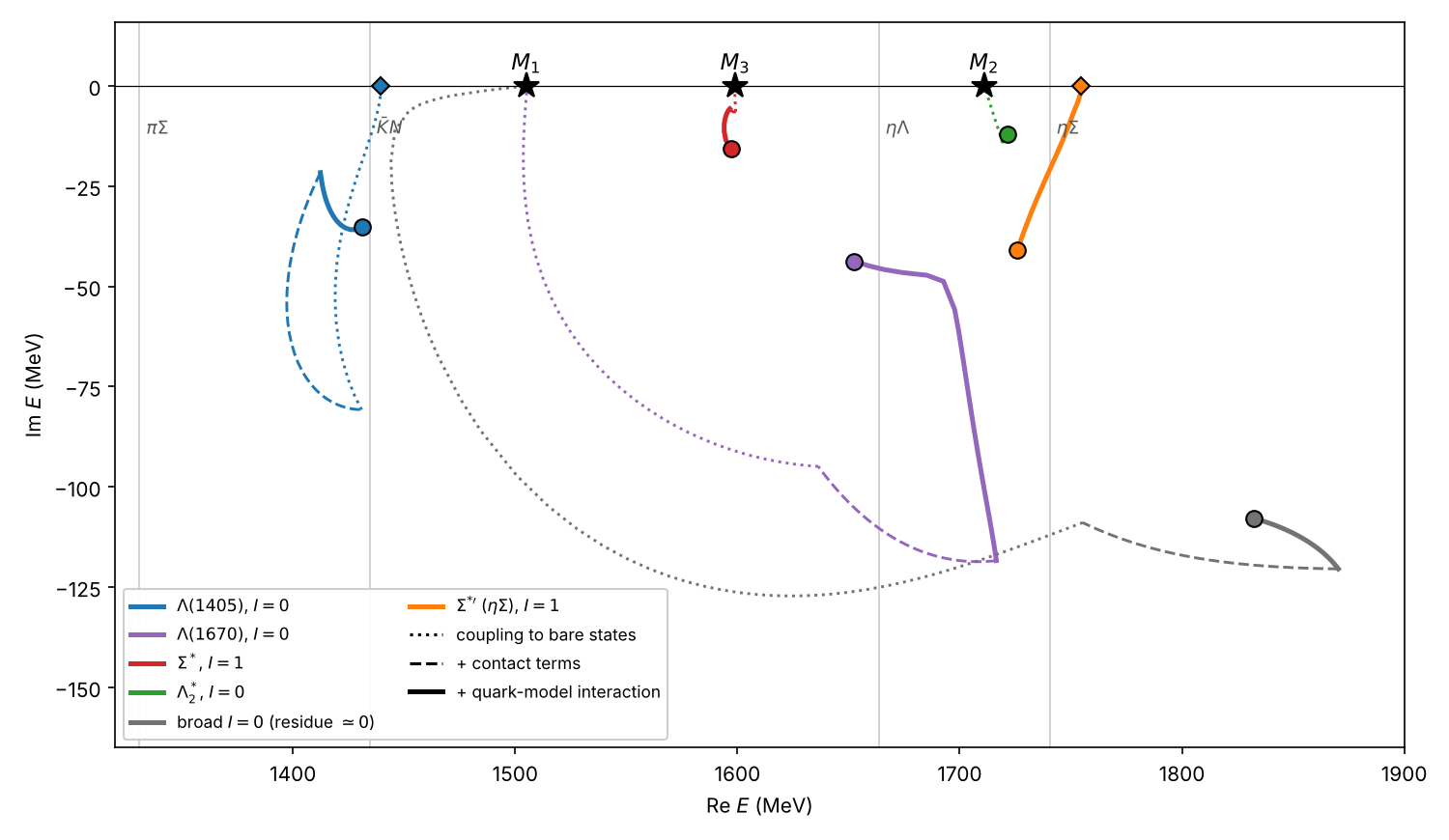}
\caption{\label{fig:trajectories} Trajectories of the poles in the complex
energy plane, from the bare masses (stars) to their final positions
(circles): coupling to the meson-baryon channels (dotted), contact terms
(dashed) and quark-model interaction (solid). The $\Lambda(1405)$ pole emerges from the
$\bar KN$ cut (diamond) when the coupling to the bare states reaches about
half of its final value. The $\Sigma^{*\,\prime}$ state, which has
no counterpart without the quark-model interaction, emerges from the
$\eta\Sigma$ cut (diamond) when that interaction reaches about $80\%$ of
its strength.
The vertical lines indicate the thresholds.}
\end{center}
\end{figure*}

The poles are listed in Table~\ref{tab:poles}, and their partial widths in
Table~\ref{tab:poleswidths}. To identify their origin we followed them in
three steps (Fig.~\ref{fig:trajectories}): starting from the bare masses,
we first switch on the coupling to the meson-baryon channels with the
contact terms and the quark-model interaction removed (dotted lines), then
the contact terms (dashed) and finally the quark-model interaction (solid).

\begin{table*}[t]
\caption{\label{tab:poles} Poles of the amplitude, $E=M-i\Gamma/2$ (in MeV),
with their isospin, Riemann sheet and origin.}
\begin{tabular}{lcccc}
\hline\hline
 & $E$ (MeV) & $I$ & Sheet & Origin \\
\hline
$\Lambda(1405)$ & $(1431.1\pm2.6)-i\,(35.3\pm4.1)$ & 0 & $uuuupppp$ & $\bar KN$ threshold \\
$\Sigma^*$      & $(1597\pm48)-i\,(15.7\pm6.8)$ & 1 & $uuuuuupp$ & $\Sigma^*$ \\
$\Lambda(1670)$ & $(1652.6^{+6.3}_{-15.5})-i\,(43.6^{+30.9}_{-16.8})$ & 0 & $uuuuuupp$ & $\Lambda^*_1$ \\
$\Lambda^*_2$   & $(1721\pm28)-i\,(12.0\pm5.4)$ & 0 & $uuuuuuup$ & $\Lambda^*_2$ \\
$\Sigma^{*\,\prime}$    & $(1726.0\pm4.0)-i\,(41.0\pm3.6)$ & 1 & $uuuuuuup$ & $\eta\Sigma$ threshold \\
\hline\hline
\end{tabular}
\end{table*}

\begin{table}[t]
\caption{\label{tab:poleswidths} Partial widths (in MeV) of the poles of
Table~\ref{tab:poles}, obtained from the decomposition of the pole width
into the open channels.}
\begin{tabular}{lrrrrr}
\hline\hline
 & $\pi\Lambda$ & $\pi\Sigma$ & $\bar KN$ & $\eta\Lambda$ & Total \\
\hline
$\Lambda(1405)$ & 0.0  & 70.6 & --- & --- & 70.6 \\
$\Sigma^*$      & 15.1 & 15.6 & 0.8 & --- & 31.4 \\
$\Lambda(1670)$ & 0.0  & 67.9 & 19.4 & --- & 87.3 \\
$\Lambda^*_2$   & 0.0  & 21.1 & 2.1 & 0.8 & 24.0 \\
$\Sigma^{*\,\prime}$    & 37.7 & 42.3 & 1.4 & 0.0 & 81.3 \\
\hline\hline
\end{tabular}
\end{table}

\subsubsection*{$\Lambda(1405)$}
\begin{figure}[t]
\begin{center}
\figfile{\columnwidth}{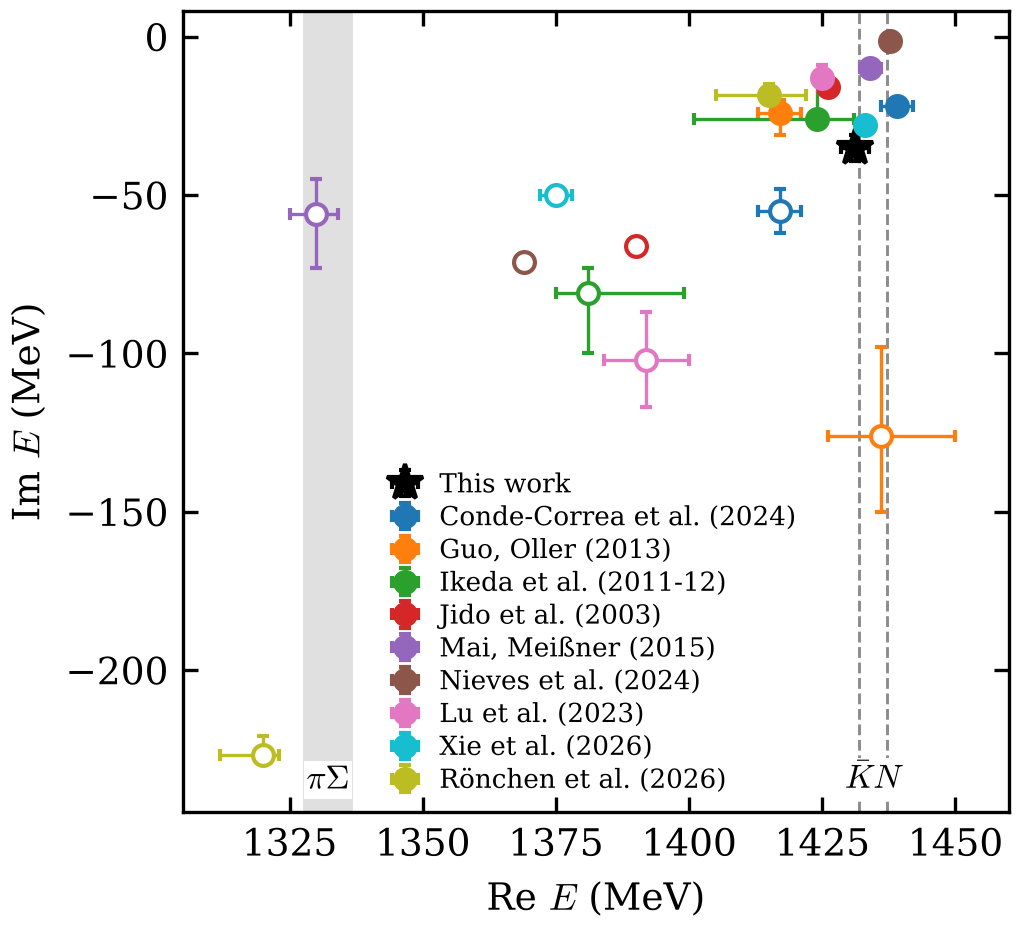}
\caption{\label{fig:poles1405} Poles of the $\Lambda(1405)$ region in the
complex energy plane, $E=M-i\Gamma/2$, from Table~\ref{tab:poles1405}:
this work (star), our previous work~\cite{Conde-Correa:2024qzh} and other
analyses~\cite{Guo:2012vv,Ikeda:2011pi,Ikeda:2012au,Jido:2003cb,Mai:2014xna,Nieves:2024dcz,Lu:2022hwm,Xie:2026hpp,Ronchen:2026ulw}.
Filled (open) circles denote the higher (lower) pole of each analysis.
The shaded band marks the $\pi\Sigma$ thresholds and the dashed lines the
$K^-p$ and $\bar K^0n$ thresholds.}
\end{center}
\end{figure}

We find a single pole in the $\Lambda(1405)$ region on the relevant sheet,
at $(1431.1\pm2.6)-i\,(35.3\pm4.1)$ MeV, just below the $K^-p$ threshold. It
is an isoscalar state, which decays only into $\pi\Sigma$, and whose
couplings to $\bar KN$ and $\pi\Sigma$ are of similar strength. This pole is
not the bare $\Lambda^*_1$ state: as the coupling to the bare states is
switched on, it emerges from the $\bar KN$ cut, just above the $\bar KN$
thresholds. It is therefore a $\bar KN$ quasi-bound state generated by the
attraction that the coupling with the bare three-quark states produces near
threshold. The contact terms then move it below threshold, and the
quark-model interaction shifts it back towards the $K^-p$ threshold. Its
position is close to the higher pole of chiral unitary approaches, although
its width is larger (Table~\ref{tab:poles1405} and Fig.~\ref{fig:poles1405}). In particular, its
mass agrees with that of the higher pole of the recent off-shell chiral
analysis of Ref.~\cite{Xie:2026hpp}, $(1433\pm1)-i\,(28\pm2)$ MeV, obtained
from essentially the same data with a very different dynamics, while its
width is larger by about $1.5\sigma$. We find no second, broader
pole at lower energies. This contrasts with our previous
work~\cite{Conde-Correa:2024qzh}, where two poles were found around $1.4$ GeV when
evaluating the $\bar KN$ system. In that case, the effect of lower $\pi Y$ channels and the
coupling with the baryon spectrum was encoded in an optical potential which took into
account the flux loss of $\bar KN$. The present work has explicitly described
these degrees of freedom, so its conclusions are more robust.

The absence of the lower pole in our calculation can be traced back to the underlying meson--baryon dynamics. In chiral unitary approaches, both poles originate from the Weinberg--Tomozawa interaction: the isoscalar attraction in the $\bar KN$ channel is primarily responsible for the emergence of the higher pole, whereas the attractive interaction in the $\pi\Sigma$ channel, whose strength increases with the meson energy, drives the formation of the lower and broader pole~\cite{Jido:2003cb, Hyodo:2011ur, Meissner:2020khl}. Our framework does not incorporate an equivalent mechanism for the generation of the latter. Instead, the $\pi\Sigma$ interaction arises from the quark-exchange RGM kernel, the coupling to bare baryon states, and the additional contact terms. None of these mechanisms, either individually or in combination, provides sufficient attraction in the isoscalar $\pi\Sigma$ channel to generate a second pole. In particular, the isoscalar contact interaction favoured by the fit to experimental data is repulsive. Within our approach, the emergence of the $\Lambda(1405)$ pole is primarily driven by the coupling to the bare $\Lambda^*_1$ state, whose mass lies approximately $70$ MeV above the $\bar KN$ threshold.

This should not, however, be interpreted as evidence against the existence of the second pole. Rather, it highlights the extent to which its properties remain less constrained by experimental data than those of the higher pole. The lower pole is generally located below the $\bar KN$ threshold, in the vicinity of the $\pi\Sigma$ threshold, and is therefore less directly constrained by the available $K^-p$ scattering data. Moreover, its manifestation in the $\pi\Sigma$ invariant-mass distributions is intertwined with the details of the production mechanism. As a result, its extracted position exhibits a considerable spread among different theoretical analyses (Table~\ref{tab:poles1405} and Fig.~\ref{fig:poles1405}), with its mass ranging from approximately $1320$ to beyond $1430$ MeV and its half-width from about $25$ to more than $200$ MeV. Such a substantial dispersion suggests a significant sensitivity to the underlying theoretical assumptions, including the regularization scheme, subtraction constants, higher-order contributions, and the specific mechanisms incorporated into the interaction kernel. The recent J\"ulich--Bonn analysis~\cite{Ronchen:2026ulw} provides a particularly illustrative example. While its higher pole, located at $1415-i\,18.5$ MeV, is broadly consistent with those obtained in chiral unitary approaches, its lower pole, located at $1320-i\,227$ MeV, is considerably broader and originates predominantly from $\rho$-meson exchange in the $\pi\Sigma$ channel rather than from the Weinberg--Tomozawa interaction. Furthermore, the authors themselves acknowledge that the uncertainties associated with this pole are likely underestimated. Evidence supporting a two-pole scenario has also been obtained from analyses of lattice QCD spectra at a pion mass of approximately $200$ MeV~\cite{BaryonScatteringBaSc:2023zvt}, although the connection between these results and the physical point requires further investigation. Our findings demonstrate that a satisfactory description of the experimental data considered in this work can also be achieved with a single-pole scenario when a different microscopic realization of the meson--baryon dynamics is employed. We therefore conclude that, while the existence of a second pole cannot be excluded, its emergence and properties remain strongly dependent on the underlying theoretical framework, and its presence is not unambiguously required by the experimental data currently available.

\subsubsection*{$\Lambda(1670)$}
The pole of the bare $\Lambda^*_1$ state, on the sheet with the $\bar KN$
channels unphysical, moves continuously from the bare mass as the coupling
is switched on, and is very broad before the quark-model interaction is
included. The $\eta\Lambda$ interaction of the quark model
drags it below the $\eta\Lambda$ threshold, to
$1652.6-i\,43.6$ MeV, $11$ MeV below the threshold. Its coupling to
$\eta\Lambda$ is about one order of magnitude larger than those to the other
channels, so that it can be interpreted as an $\eta\Lambda$ quasi-bound
state. It decays into $\pi\Sigma$ ($78\%$) and $\bar KN$ ($22\%$). It is the
state responsible for the rise of the $\eta\Lambda$ cross section at
threshold. Its mass is about 20-30 MeV lower and its width larger than those of the
$\Lambda(1670)$, which could be the reason why the theoretical $\eta\Lambda$ cross section is flatter than the experimental data for large $p_{\rm lab}$.

\subsubsection*{Weakly coupled states.}
The bare $\Sigma^*$ and $\Lambda^*_2$ states are weakly coupled to the
meson-baryon channels, as $g_8< g_1$, and give rise to narrow poles close to
their bare masses, at $1597-i\,15.7$ and $1721-i\,12.0$ MeV. Their positions
follow those of the bare states and are therefore only loosely determined
by the data. The $\Sigma^*$ decays into $\pi\Lambda$ and $\pi\Sigma$ in
similar proportions, with only $2\%$ into $\bar KN$, which explains the very
small structure it produces in the $K^-p$ cross sections around
$p_{\rm lab}\simeq580$ MeV/c. It is tempting to assign the $\Sigma^*$ pole found at $\sim 1.6$ GeV to the $\Sigma(1620)$ state reported by Ref.~\cite{VanHorn:1974bc}, with a mass between $1.60$--$1.65$ GeV and a width around $40$--$100$ MeV~\cite{ParticleDataGroup:2026mpi}. This state mostly decays to $\pi\Lambda$ and $\pi\Sigma$, with a small branching to $\bar K N$, which agrees with our findings.

\subsubsection*{Dynamically generated $\eta\Sigma$ state.}
The quark-model interaction generates an additional isovector pole, dubbed $\Sigma^{*\,\prime}$, at
$(1726.0\pm4.0)-i\,(41.0\pm3.6)$ MeV, $14.5$ MeV below the $\eta\Sigma$
threshold, which has no counterpart without that interaction. Its dominant
coupling is to $\eta\Sigma$, so that it can be interpreted as an
$\eta\Sigma$ quasi-bound state. It decays into $\pi\Lambda$ and $\pi\Sigma$
with similar widths and only $2\%$ into $\bar KN$, which makes it hardly
visible in $K^-p$ reactions. When the quark-model interaction is
scaled by a factor $x$, the pole emerges from the $\eta\Sigma$ cut, about
$14$ MeV above threshold, for $x\simeq0.80$, and moves below threshold,
onto the sheet connected with the physical region, only for $x\gtrsim0.93$
(Fig.~\ref{fig:trajectories}).
Since it requires most of the strength of the quark-model interaction, its
existence depends on the details of the $\eta\Sigma$ interaction of the
quark model. The only experimental $\Sigma$ baryon in this energy region
is the $\Sigma(1750)$ state~\cite{ParticleDataGroup:2026mpi}, whose decay properties to $\bar KN$, $\pi\Sigma$ and $\pi\Lambda$ channels
are in line with the $\Sigma^{*\,\prime}$ ones.
However, the $\Sigma(1750)$ has a dominant $\eta\Sigma$ branching fraction, which points to a mass above the $\eta\Sigma$ threshold, at $1.74$ GeV.

We also find a broad isoscalar pole at $(1832\pm55)-i\,(108\pm7)$ MeV. It
also originates from the bare $\Lambda^*_1$ state, on the sheet with all the
channels unphysical, from which it departs very rapidly as the coupling is
switched on. This could be a candidate for the experimental $\Lambda(1800)$ state~\cite{ParticleDataGroup:2026mpi}.
However, its residues are five orders of magnitude smaller than those of
the other poles, so that it probably has no visible effect on the amplitude; thus it has not been
included in Table~\ref{tab:poles}.

\begin{table*}[t]
\caption{\label{tab:poles1405} Position of the poles of the $\Lambda(1405)$
(in MeV) in the $I=0$ sector, compared with our previous
work and with other analyses.}
\begin{tabular}{lll}
\hline\hline
 Pole 1 & Pole 2 & Reference \\
\hline
 $(1431.1\pm 2.6) - i\,(35.3\pm4.1)$ & --- & {\bf This work} \\
 $(1439\pm 3) - i\,(22\pm2)$ & $(1417\pm4)-i\,(55\pm7)$ & \cite{Conde-Correa:2024qzh} \\
 $(1417\pm4)-i\,(24_{-4}^{+7})$ & $(1436_{-10}^{+14})-i\,(126_{-28}^{+24})$ & \cite{Guo:2012vv} \\
 $(1424^{+7}_{-23}) -i\,(26^{+3}_{-14})$ & $(1381_{-6}^{+18})-i\,(81_{-8}^{+19})$ & \cite{Ikeda:2011pi,Ikeda:2012au} \\
 $1426-16\,i$ & $1390-66\,i$ & \cite{Jido:2003cb}\\
 $(1434\pm2)-i\,(10_{-1}^{+2})$ & $(1330_{-5}^{+4})-i\,(56_{-11}^{+17})$ & \cite{Mai:2014xna}\\
 $1437.7-i\,1.25$ & $1369-i\,71.2$ & \cite{Nieves:2024dcz} \\
 $(1425\pm1)-i\,(13\pm4)$ & $(1392\pm 8)-i\,(102\pm15)$ & \cite{Lu:2022hwm} \\
 $(1433\pm1)-i\,(28\pm2)$ & $(1375\pm3)-i\,(50\pm1)$ & \cite{Xie:2026hpp} \\
 $(1415^{+7}_{-10})-i\,(18.5^{+1.0}_{-3.5})$ & $(1320^{+3}_{-8})-i\,(227^{+2.5}_{-6})$ & \cite{Ronchen:2026ulw} \\
\hline\hline
\end{tabular}
\end{table*}

\section{Summary}\label{sec:summary}

In this work we have extended our previous constituent quark model analysis
of the $\bar KN$ interaction to a coupled-channel calculation including the
eight $S=-1$, $Q=0$ meson-baryon channels in the particle basis, so that the
open $\pi\Lambda$ and $\pi\Sigma$ channels, previously described by an
optical potential, are treated explicitly. The meson-baryon interaction
derived with the RGM has been supplemented by the coupling to bare
three-quark $J^P=\frac{1}{2}^-$ states, with the flavour structure fixed by
$SU(3)$ symmetry and free bare masses, and by short-range contact terms in
the isoscalar and isovector sectors. With fifteen free parameters, the model
describes simultaneously the low-energy $K^-p$ cross sections into all open
channels and into $\eta\Lambda$ near threshold, the threshold branching
ratios, the kaonic hydrogen shift and width, the CLAS photoproduction line
shapes and the ALICE $K^-p$ correlation function, with a reasonable global description.

The bare masses preferred by the data are compatible with quark-model
predictions for the lowest $\Lambda^*$ and the $\Sigma^*$, while the second $\Lambda^*$ lies somewhat above them, and the coupling to the meson-baryon channels is dominated by
the flavour singlet. The pole structure of the amplitude has a simple
interpretation. The coupling to the lowest bare $\Lambda^*$ state, about $70$
MeV above the $\bar KN$ threshold, generates a single $\Lambda(1405)$ pole at
$(1431.1\pm2.6)-i\,(35.3\pm4.1)$ MeV, which emerges from the $\bar KN$
threshold as a quasi-bound state, while the bare state itself is turned by
the $\eta\Lambda$ interaction of the quark model into an $\eta\Lambda$
quasi-bound state at $1653-i\,44$ MeV, a $\Lambda(1670)$ candidate. The
octet states are weakly coupled and give rise to narrow poles close to their
bare masses, and the quark-model interaction generates an isovector
$\eta\Sigma$ quasi-bound state at $1726-i\,41$ MeV.

Some tensions remain, which delimit the limitations of the model: the
threshold ratio $R_n$, the width of kaonic hydrogen, the $\pi^0\Sigma^0$
line shape in photoproduction and the $\eta\Lambda$ cross section above its
maximum. Natural extensions of this work are the
microscopic calculation of the bare-state vertices with the $^3P_0$
model~\cite{Aguilar:2024odr}, the inclusion of the short-range chiral
dynamics that would replace the phenomenological contact terms, and the
inclusion of the $\Lambda(1520)$ in $D$-wave.

\begin{acknowledgments}
This work has been partially funded
by the Escuela Politécnica Nacional under projects PIS-22-04 and PIM 23-01;
HADRON-2030 which receives
funding from the European Union’s Horizon Europe research and innovation programme
under Grant Agreement No. 101292522; COST Action CA24159 'Structure and Spectroscopy of Hadrons Research Project (SHARP)',
supported by COST (European Cooperation in Science and Technology);
the Spanish MICIU/AEI/10.13039/501100011033 grant No. PID2025-171348NB-I00 and
PID2022-140440NB-C22; Junta de Castilla y León grant
SA091P24 under program EDU/841/2024; Junta de Andalucía under contract no. PAIDI FQM-370.

\end{acknowledgments}

\bibliographystyle{apsrev4-1}
\bibliography{referencias}

\end{document}